# Controlling disorder in monolayers of self-assembled block copolymer micelles

*Arash Pirouz,[1,2] Ioannis Papakonstantinou[3] and Martyna Michalska[1,2]*

*[1]Department of Mechanical Engineering, University College London, Torrington Place, London WC1E 7JE, UK.*

*[2]Manufacturing Futures Lab, UCL East, Marshgate, London E20 2AE, UK.*

*[3]Photonic Innovations Lab, Department of Electronic and Electrical Engineering, University College London, Torrington Place, London WC1E 7JE, UK.*

*email: m.michalska@ucl.ac.uk

**Abstract:** Between perfect order and randomness lies correlated disorder, a hidden form of structural organization that underpins the optical, wetting and biological functions of many natural surfaces. Yet engineered nanopatterns are still described almost entirely by pitch and feature size, and their degree of order is rarely controlled or quantified. Here we show that the degree of order in block copolymer micelle monolayers can be set in solution, before the film forms. For a single polystyrene-block-poly(2-vinylpyridine) of a fixed molecular weight ($M_n$ 195-*b*-165 kg $mol^{-1}$) in *m*-xylene, the dissolution temperature ($T_{diss}$) sets the equilibrium micelle size (mean radii 27–49 nm) and dispersity, while concentration sets their areal density, together determining how the micelles pack. Spin-coating the cooled solution yields monolayers with pitches of 86–247 nm and order ranging from glassy packing to positional correlations extending over about eight pitches, without substrate functionalization, metal infiltration or post-assembly annealing. We introduce a dimensionless order metric that ranks processing conditions by the intermediate-range order they produce, and show that six of nine conditions suppress large-scale density fluctuations, consistent with class III hyperuniformity. Order thus becomes a tunable, quantifiable design parameter alongside pitch and feature size, enabling systematic studies of how it shapes surface function.

## 1. Introduction

Perfect structural order and uncorrelated (Poissonian) disorder are the two extremes of the disorder spectrum. In between lies a continuum of correlated-disorder structures. The position of a many-particle system along this spectrum strongly influences its physical properties.[1,2] From the iridescent feathers of birds and the brilliant white scales of beetles to multi-functional nanoprotrusions on insect wings, nature shows how nanostructures with varying spatial order can manipulate light and enable efficient biological functions.[3–6] Reproducing such designs with controlled disorder offers a route to understanding and harnessing these functions.[7] In this regard, the greatest progress has been made in photonics, where controlled disorder is used to tailor wave-matter interactions and produce spectral responses distinct from those of both ordered and uncorrelated structures.[8–11]

Over the past two decades, disordered hyperuniform materials have emerged as a particularly important class within this regime.[12] Like crystals, they suppression of large-scale density fluctuations; like liquids and glasses, they are statistically isotropic and lack Bragg peaks.[12] In reciprocal space, this appears in the structure factor $S(q)$, which describes density correlations as a function of wave vector $\boldsymbol{q}$: for hyperuniform systems, $S(q)$ vanishes as $q \rightarrow 0$.[13] In real space, a two-dimensional point pattern is considered hyperuniform if the variance in the number of points within a circular window grows more slowly than the window’s area as the window size increases.[14] The degree of suppression of these fluctuations has been used to classify hyperuniform patterns.[15]

Hyperuniform patterns exhibit distinctive optical functions, including isotropic photonic bandgaps,[16] free-form waveguiding,[17] and optimal color-sensing.[18] More broadly, correlated disorder is now used as a design strategy, from suppressing diffraction and diffuse scattering in augmented-reality displays,[19] to structural-color paints[20] and biomimetic films.[21] Beyond wave-matter interactions, the role that spatial disorder plays in interface-mediated functions such as wetting, cell-material interactions, remains comparatively underexplored. There, patterns are typically characterized solely by mean pitch and feature size, even though layouts with identical values can differ substantially in spatial order. Variations in spatial order are often an unintended outcome of the fabrication process. Where disorder was deliberately introduced, it was rarely quantified, and its reported effects range from pronounced, as in the differentiation of human mesenchymal stem cells, to unresolved, as in the activity of mechano-bactericidal surfaces.[22,23] Exploiting disorder in these fields is hindered by two challenges: (i) quantifying and comparing disordered patterns is difficult, and (ii) at the nanoscale, fabrication involves a trade-off between scalability and control over the degree of disorder.

First, disordered patterns can be characterized by several descriptors, each capturing only one aspect of the disorder. Without a single measure combining the strength and extent of order, such patterns are hard to rank or to relate to the processing parameters that can be controlled. Second, few fabrication routes tune disorder deliberately, reproducibly and at scale. Two-photon polymerization, direct laser writing and electron-beam lithography can write any designed point pattern, but they require specialized equipment and are limited in throughput and area. By contrast, self-assembly approaches, such as block copolymer (BCP) and nanosphere lithography, are scalable and low-cost but offer limited control over disorder, and exploiting it in BCP assemblies has mainly required additional processing.[24–26] In a recent example, a single-grain array of sphere-forming poly(styrene)-*block*-poly(2-vinylpyridine) (PS-*b*-P2VP) was first formed using a brush layer, shear alignment, and solvent-vapor annealing, and its orientational and positional disorder was then tuned by metal infiltration and post-assembly annealing followed by quenching, six steps in total.[27] What is still missing is a route in which the degree of disorder, including disordered hyperuniform states, is set during self-assembly itself rather than imposed afterwards, together with a compact, quantitative description linking the measured order directly to the processing parameters.

BCP micelle lithography is well placed to provide such a route. BCP chains assemble into micelles in a selective solvent, and spin-coating packs them into a monolayer that can serve as an etch mask.[28–30] As the solvent film evaporates, lateral capillary (immersion) forces draw the micelles into hexagonally ordered domains.[31] However, nonequilibrium conditions caused by fast evaporation, suboptimal micelle density, and size dispersity prevents perfect packing, so crystalline domains coexist with disordered, “liquid-like” regions.[32] The resulting patterns lack long-range order but retain intermediate-range correlations. Micelle size and dispersity determine how the micelles pack, yet changing them has typically required synthesizing a new polymer.[33,34] Stimulus-responsive systems offer an alternative: polymer chains alter their arrangement and yield new structures responding to a stimulus such as temperature, without changing the polymer chemistry.[35]

Here, we introduce a thermo-responsive PS-*b*-P2VP system in *m*-xylene, in which the dissolution temperature, $T_{\text{diss}}$, sets the equilibrium micelle size and dispersity, which are retained on cooling, while polymer concentration independently controls the areal density of micelles ($\rho$, micelles per $\mu m^2$) up to saturation of the monolayer. The disorder of the final monolayer is thus programmed in solution, with no metal infiltration, surface functionalization, or post-assembly annealing. With a single polymer of fixed molecular weight, one spin-coating step produces monolayers with mean micelle radii of 27–49 nm, mean pitches of 86–247 nm, and degrees of correlated disorder ranging from glassy packing to order extending over about eight pitches. We characterize these patterns with complementary descriptors (the pitch, bond-orientational order $\Psi_6$, the pair-correlation function $g(r)$, and the structure factor $S(q)$, and derive from $S(q)$ a dimensionless first-peak order index, $O_1$, that combines local packing quality with the extent of order, allowing conditions of different pitch to be ranked on a single scale. Analysis of local density fluctuations further shows that six of the nine conditions are consistent with class III hyperuniformity. In previous work, we developed BCP lithography processes to tailor the height, aspect ratio and sidewall profile of nanostructures on silicon and glass, with patterning demonstrated over 6-inch wafers.[28,29] Here, we show that the degree of order of the pattern can be tuned as well as its pitch. Combined with that control over geometry and wafer-scale patterning, this makes BCP micelle lithography a scalable, low-cost platform for relating spatial order systematically to surface function.

## 2. Results and discussion

### 2.1. Thermo-responsive micelle organisation enables size and dispersity tunability

The entire process of tuning disorder consists of two steps: (i) dissolving the polymer at certain concnetration C and $T_{diss}$, and (ii) spin-coating the cooled solution onto unmodified silicon or glass (Fig. 1a). Overall, the turbidity of PS-*b*-P2VP solutions in ***m***-xylene visibly decreased as $T_{diss}$ increased (Fig. 1a). Cooling the solutions did not restore the turbidity, indicating that the micelles formed at higher $T_{diss}$ are kinetically trapped at room temperature (Fig. 1c). To characterize this reorganization, we prepared solutions at different $T_{diss}$ and concentrations (Table 1) and spin-coated them onto silicon substrates. Atomic force mciroscopy (AFM) images showed that higher $T_{diss}$ produced smaller micelles and a higher $\rho$ at fixed concentration (Fig. 1a), consistent with the redistribution of the same polymer mass among a larger number of smaller aggregates. For each micelle, we measured the radius of its projection onto the ***xy*** plane and its maximum height. Neither changed significantly with polymer concentration at a fixed $T_{diss}$ (Supplementary Fig. 1). In contrast, increasing $T_{diss}$ reduced both the mean radius and mean height of the micelles and narrowed their distribution (Fig. 1b). The mean radius was 49 ± 7 nm at 35 °C, 45 ± 5 nm at 55 °C, and 27 ± 3 nm at 75 °C. The height distribution narrowed in the same manner (Fig. 1b). Above 75 °C, further increases in $T_{diss}$ produced no significant change in micelle size, defining the accessible tuning range (Supplementary Fig. 2). $T_{diss}$ therefore provides a single processing parameter that sets both the size and the dispersity of the micelles, without changing the polymer chemistry.

**Table 1| Micelle size is set by dissolution temperature.** Sample IDs for each condition (concentration C = 1, 2, or 3 mg $mL^{-1}$, C1-C3; and $T_{diss}$ = 35, 55, or 75 °C are abbreviated as C$T_{diss}$) and the corresponding micelle radius and height measured by AFM. Radius and height are given as mean ± SD.

| $T_{diss}$ (°C) | Sample ID | | | Radius (nm) | Height (nm) |
| --- | --- | --- | --- | --- | --- |
| | **1 mg $mL^{-1}$** | **2 mg $mL^{-1}$** | **3 mg $mL^{-1}$** | | |
| 35 | C1T35 | C2T35 | C3T35 | 49 ± 7 | 55 ± 10 |
| 55 | C1T55 | C2T55 | C3T55 | 45 ± 5 | 47 ± 6 |
| 75 | C1T75 | C2T75 | C3T75 | 27 ± 3 | 23 ± 2 |

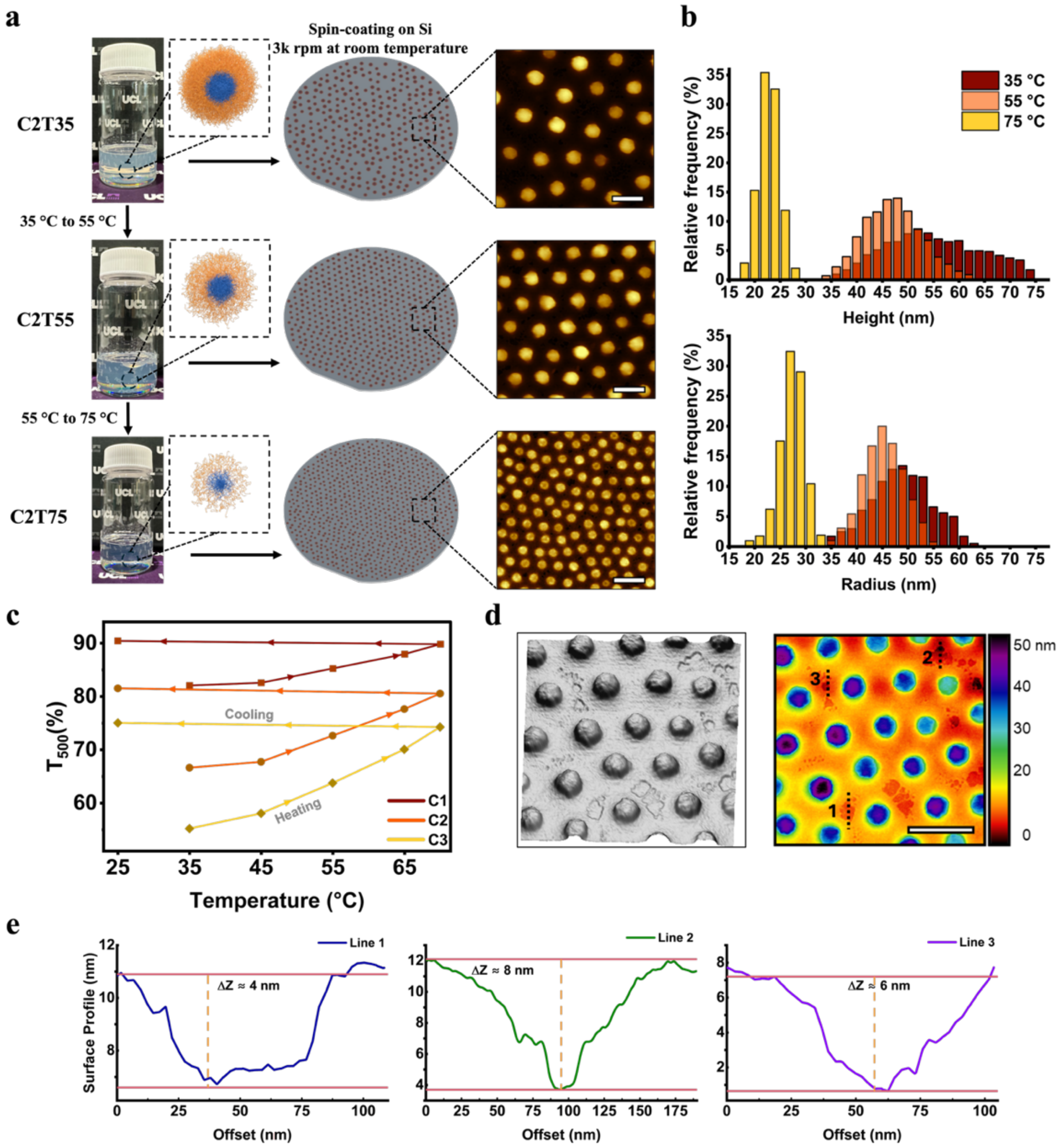

**Fig. 1 | The dissolution temperature sets micelle size and number before film formation. a** Schematic of the procedure, shown for 2 mg $mL^{-1}$. **Left:** Solutions at increasing $T_{diss}$ become less turbid as the micelles shrink. **Middle:** After spin-coating on Si wafer the micelles are smaller and more numerous at higher $T_{diss}$. **Right:** Corresponding liquid AFM images (scale bars, 200 nm). **b** Histograms of micelle height and radius from AFM at each $T_{diss}$. Because micelle size is independent of polymer concentration (Supplementary Fig. 1), data from all concentrations were pooled (15 AFM images; $n > 15,000$ micelles per $T_{diss}$). **c** Optical transmission at 500 nm of 1, 2 and 3 mg $mL^{-1}$ solutions in *m*-xylene prepared at 35 °C, measured while heating from 35 to 70 °C in a temperature-controlled cell holder and after cooling to 25 °C. Transmission increased on heating and did not change on cooling, indicating that the reorganization proceeds in one direction only. **d Left:** Three-dimensional AFM image of a region with partial coverage. **Right:** Height image of the same area (scale bar, 200 nm). **e Left to right:** Corresponding $Z$ profile of the dashed lines in panel d, showing thickness of the residual layer.

High-resolution liquid AFM imaging of the monolayer allowed us to measure directly the thickness of the residual polymer layer covering the substrate between micelles (Fig. 1c). This layer forms through preferential adsorption of P2VP onto the native oxide of the silicon substrate and through collapsed entanglements between the coronas of adjacent micelles. [27,36] Because the solutions are dilute (maximum concentration ~0.5wt%), the monolayer leaves small regions of bare substrate, and comparing their height with that of the surrounding film gives the layer thickness directly. Across all conditions, it ranges from ~4 to 8 nm, which is thin relative to the micelles, allowing for its removal by a short oxygen plasma before etching without significantly eroding the mask.[37]

Micelle size is set by an equilibrium that depends on $T_{diss}$. In a selective organic solvent, the aggregation number of polymer chains in a micelle ($N_{agg}$) is set by a balance between the interfacial free energy of the core, which favors growth, and the entropic penalties of core-chain stretching and corona repulsion, which oppose it.[38,39] At fixed polymer concentration, a smaller $N_{agg}$ necessarily corresponds to a larger total number of aggregates. Our observations indicate that $T_{diss}$ shifts where this balance settles in *m*-xylene: heating produces smaller and more uniform micelles, distributed among a correspondingly larger number of aggregates (Fig. 1a).

The structures formed at each temperature are equilibrium states. Three observations establish this. The change in turbidity on heating was immediate, indicating no significant barrier to reorganization (Fig. 1c). The resulting structure depended only on the highest temperature reached and not on the thermal path: solutions taken from room temperature to 35 °C, cooled, and then heated to 55 °C were indistinguishable from those heated directly to 55 °C (Supplementary Fig. 3). And the structures were indefinitely stable, with solutions stored for three years reproducing their original micelle size. Each $T_{diss}$ therefore accesses a distinct, rapidly attained, and persistent state.

Reorganization proceeds in one direction. Although the micelles respond immediately to heating, inferred by the immediate change in the solution turbidity, cooling did not restore the initial turbidity (Fig. 1c). This asymmetry is expected: a reduction in $N_{agg}$ can proceed by fission, or by the expulsion of individual chains that subsequently form new aggregates, whereas growth would require two micelles to fuse, forcing their swollen PS coronas to interpenetrate before the cores could merge. The state reached at $T_{diss}$ in solution is therefore the state deposited on the substrate, regardless of subsequent handling.

To test whether this behavior reflects the solvent–polymer interaction, we examined the micellization of PS-*b*-P2VP in toluene, which is also selective for the PS block and has a solubility parameter and surface tension closely matched to those of *m*-xylene.[40] At 35 °C, micelles formed in toluene were smaller than those in *m*-xylene in both radius and height, consistent with the lower turbidity of the toluene solution. On heating, the two systems diverged: micelle in *m*-xylene shrank in size, whereas those in toluene remained essentially unchanged (Supplementary Fig. 4, 5). Why two solvents so similar by bulk measures should differ so markedly in the temperature sensitivity of micelle assembly is not resolved by the present data and would require measurement of the solution-state structures and of the temperature dependence of the core–solvent interfacial tension. We note it here as an open question, since the effect is large, reproducible, and, as we show below, directly useful.

Whatever its origin, the reorganization gives a single processing parameter that sets both the mean micelle size and its dispersity, without any change to the polymer chemistry, and fixes them before deposition. Because the packing of micelles into a monolayer upon spin-coating is governed by the same two quantities, $T_{diss}$ provides direct access to the degree of disorder in the resulting pattern, which we examine next.

## 2.2. Polymer concentration provides independent control over areal density

The second variable affecting micelle packing is the number of aggregates present in the drying film. As depicted in Fig. 1a, $T_{diss}$ alters the total number of aggregates, but it does so concurrently with the micelle size, so the two cannot be varied independently. Polymer concentration provides a route to the number of aggregates alone. At a fixed $T_{diss}$, increasing the concentration from 1 to 3 mg $mL^{-1}$ increased the number of micelles in the film (Fig. 2a), as reflected in both $\rho$, and the area fraction, $\phi$ (the fraction of the surface covered by micelles; Fig. 2b, c). The only exception occurred between C2T55 and C3T55, where the increase in concentration produced a small decrease in $\rho$ and $\phi$. The effect of concentration on $\rho$ was most pronounced at the highest $T_{diss}$, where the micelles are smallest: $\rho$ increased almost threefold from C1 to C3.

Mechanistically, the packing of BCP micelles differs from classic hard-sphere packing in one important respect: it occurs by solvent evaporation during the final stages of spin-coating, while the corona remains swollen by solvent. In situ GISAXS measurements of PS-*b*-P2VP spin-coated from a selective solvent have shown that evaporation drives initially disordered spherical micelles into an ordered BCC lattice, and that solvent is lost first from the P2VP cores and subsequently from the PS coronas.[41] At the lower concentrations used here to form a monolayer, we infer that the swollen micelles are first driven into a jammed two-dimensional packing. As evaporation continues, however, the solvated PS corona collapses onto the already collapsed P2VP core, and each micelle shrinks in place. This shrinkage affects the packing: the positions set by jamming are largely retained, but the micelles lose contact with their neighbors.

Consistent with this, the ordered domains of dry micelles in the final packing occupy an area fraction of ~0.2 (Fig. 2c), about fourfold below the value of ~0.82 expected for a random close packing of hard disks in two dimensions.[42] Jamming at this fraction would imply an effective micelle diameter during packing about twice the dry diameter, consistent with a substantially swollen corona.

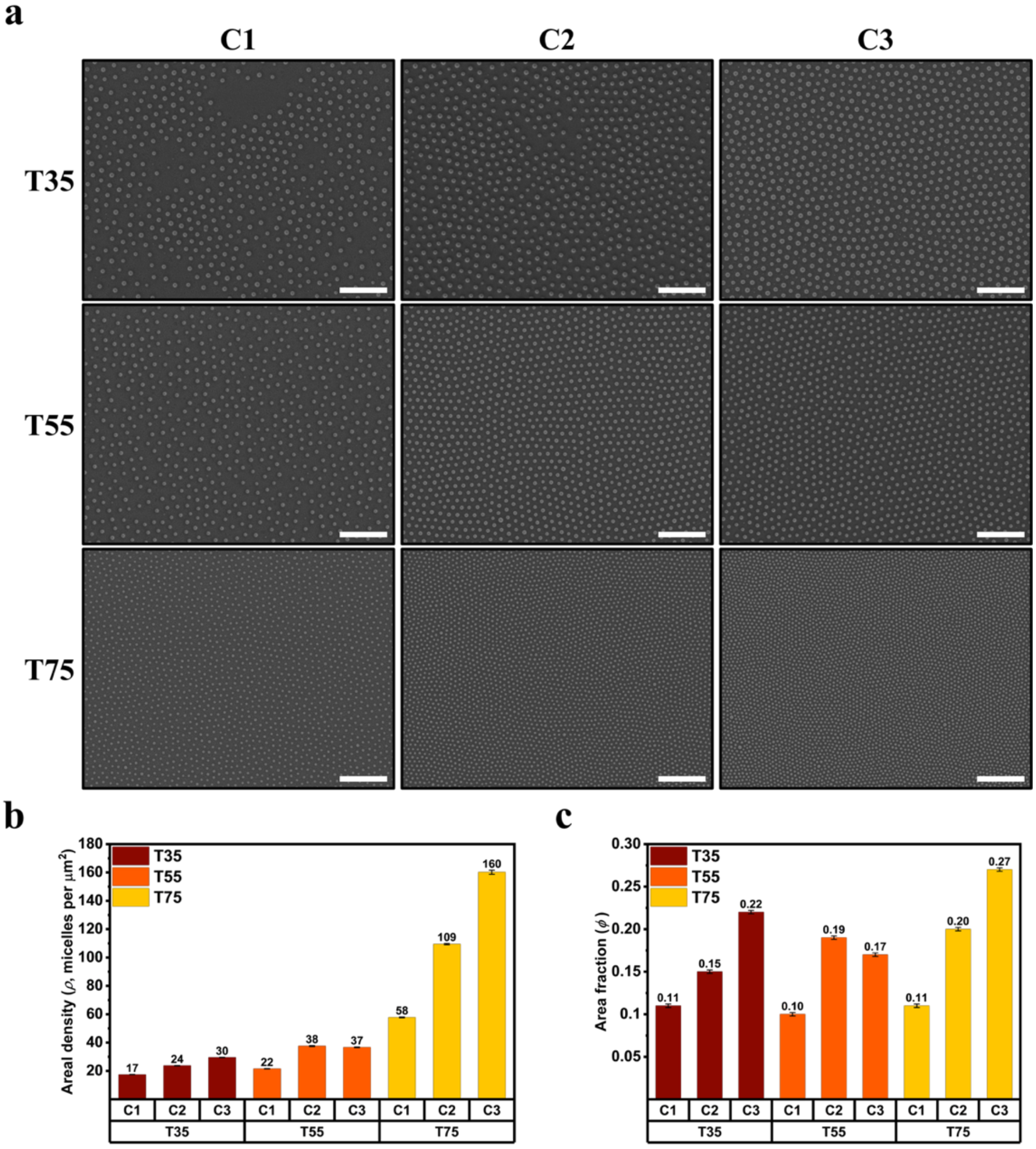

**Fig. 2 | Micelle packing across processing conditions.** **a** Representative scanning electron microscopy (SEM) images of the micelle films. At a fixed concentration, increasing $T_{diss}$ produced more numerous, smaller micelles; at a fixed $T_{diss}$, increasing the concentration produced denser packing, except between C2T55 and C3T55 (scale bars, 1 μm). **b** Areal number density, $\rho$, of micelles for each condition. At a fixed concentration, $\rho$ increased with $T_{diss}$; the effect of concentration was largest at 75 °C, where $\rho$ increased from 58 to 161 $\mu m^{-2}$ between C1 and C3. **c** Area fraction, $\phi$, the fraction of the surface covered by micelles, which followed the same trends as $\rho$ but also reflects micelle size.

## 2.3 Quantifying disorder in micelle packing

The monolayers obtained at different $T_{diss}$ and polymer concentrations showed a range of perturbations in their hexagonal packing arrangements. To quantify these differences and track how disorder evolves across processing conditions, we characterized each monolayer with a set of complementary descriptors, each sensitive to a different aspect and relevant length scale of the disorder in the system.

Micelle centers were extracted from high-resolution scanning electron microscopy (SEM) images using a custom MATLAB script (Methods), reducing each monolayer to a two-dimensional point pattern. Neighboring micelles were connected by Delanauy triangulation, and only Delaunay edges shorter than the first minimum of pair-correlation function $g(r)$, between its first and second peaks, were accepted as nearest-neighbor bonds.[43] From these coordinates, we computed four descriptors ordered from local to long-range structure. (i) $\boldsymbol{\Psi_6}$ quantifies the six-fold symmetry formed by each micelle and its nearest neighbors. Its modulus reports the quality of local hexagonal coordination, and its argument the orientation of that arrangement, which allows crystalline domains to be distinguished from liquid-like ones. (ii) **Nearest-neighbors spacing** (short-range positional order) characterizes how uniformly each micelle is spaced from its nearest neighbors. Its means defines the pitch $p$, a parameter directly relevant to etch masks. (iii) $\boldsymbol{S(q)}$, computed as two-dimensional map and as its azimuthal average, probes order at intermediate and long range. From the shape of its first peak, we derive a first-peak order index $O_1$, which quantifies the degree of order over the correlation length. Finally, (iv) $\boldsymbol{g(r)}$ describes the distribution of intermicellar distances in real space, and how far positional correlations extend.

### 2.3.1 Bond-orientational order

Bond-orientational order analysis is among the most widely used approaches in condensed matter physics for quantifying local symmetry, with applications to jamming, melting, crystallization, and cluster formation.[44,45] It has since been adopted to characterize orientational order in colloidal assemblies, soft matter systems, and nanoparticle lattices.[46,47] For a two-dimensional packing of spheres, the relevant symmetry is six-fold, and the corresponding hexatic order parameter $\Psi_6$ is defined as:

$$\psi_6 = \frac{1}{n} \sum_{k=1}^{k=n} \exp(i6\theta_k) \tag{1}$$

where $n$ is the number of nearest neighbors of the micelle of interest and $\theta_k$ is the angle between the bond to its $k^{th}$ neighbor and an arbitrary but fixed reference axis.

The modulus $|\Psi_6|$ takes values between 0 and 1, with unity indicating that the nearest neighbors form a perfect hexagon, while the argument $\arg(\Psi_6)$ gives the orientation of that local arrangement. Comparing $\arg(\Psi_6)$ between neighboring micelles therefore identifies regions sharing a common lattice orientation, allowing crystalline domains to be distinguished from liquid-like ones; the threshold applied for this classification is given in Methods. Because BCP micelles pack under nonequilibrium conditions, micelle size, dispersity, and $\rho$ may all influence the resulting orientational order, although their relative contributions are unclear.

Representative $|\Psi_6|$ maps for all conditions are shown in Fig. 3a. At 1 mg $mL^{-1}$, the abundance of micelles with low $|\Psi_6|$ can be explained by underpacking of the films ($\phi \approx 0.10$) at all three $T_{\mathrm{diss}}$. For the other conditions, however, the maps showed no discernible trend in $|\Psi_6|$ with processing conditions. The cumulative distribution functions (CDFs) of $|\Psi_6|$ (Fig. 3b) are compared at a reference value of $|\Psi_6| = 0.7$ (dashed line). The 1 mg $mL^{-1}$ films had the largest fraction of micelles below this value; for C1T55, for example, 76% of micelles had $|\Psi_6| < 0.7$, so that only 24% exceeded it. Increasing the concentration or $T_{\mathrm{diss}}$ shifted the CDF toward higher $|\Psi_6|$ in some cases but not in others, consistent with the absence of a clear trend in the maps. Among all conditions, C2T55 stood out, with 72% of micelles having $|\Psi_6| > 0.7$.

Unexpectedly, the smallest and most uniform micelles did not produce the most ordered packing, although size uniformity normally favours crystallisation in colloidal systems.[48] One possible explanation is that micelles become softer as they shrink. With increasing $T_{diss}$, the micelles shrink and their $N_{agg}$ falls, which would weaken repulsive intermicellar interactions that maintains order during packing. A second reason is the extent to which the micelles shrink on drying: because the packing is set while the coronas are swollen, a larger ratio between the solvated and dried micelle size would leave more free space between micelles once they lose contact, allowing some rearrangement before the film is fully dried. This would explain why the higher area fraction at 75 °C did not translate into higher order. Together, these effects could account for the optimum at C2T55, which combines a narrow size distribution with relatively large micelles.

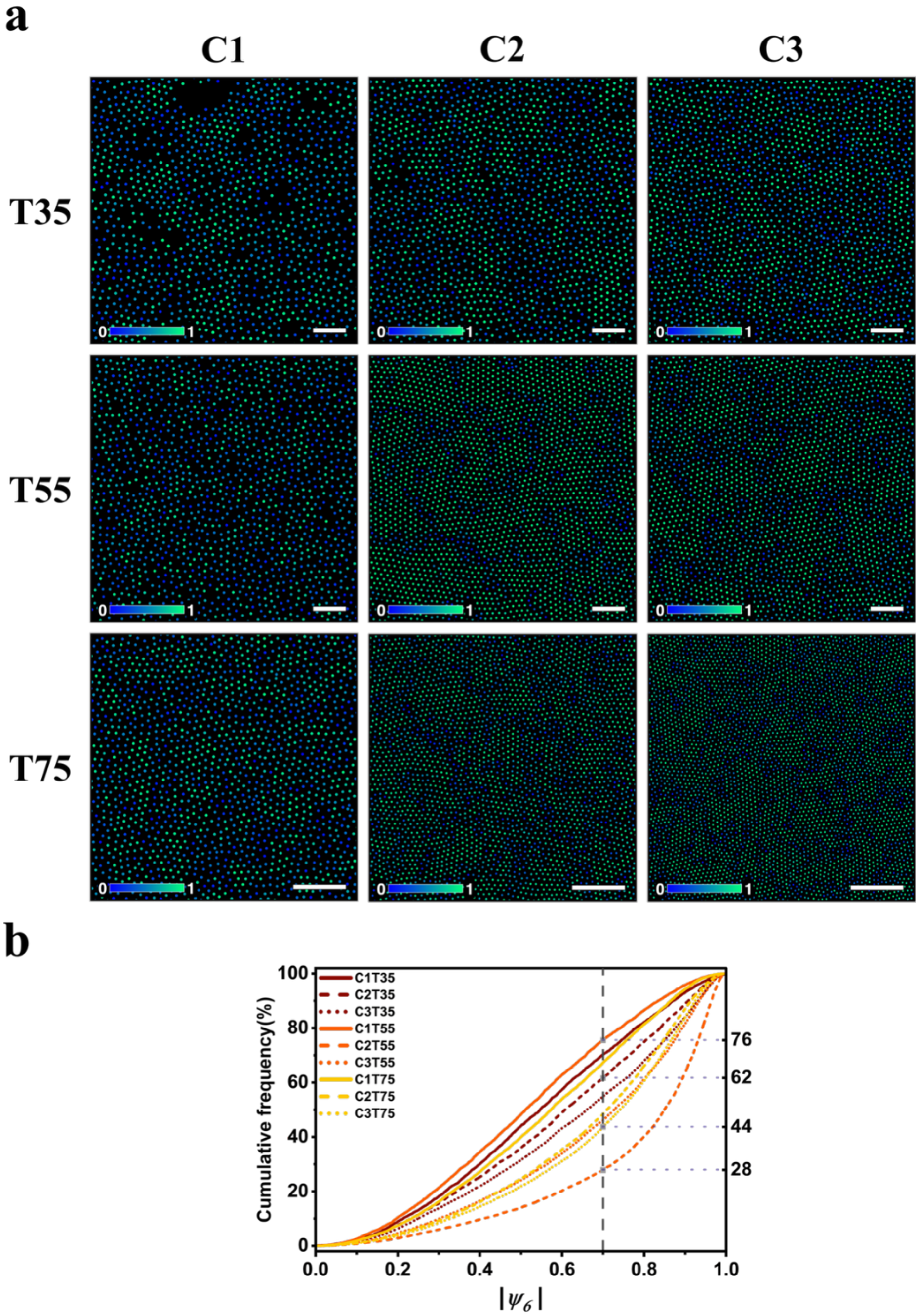

**Fig. 3 |Local orientational order. a** Representative maps of $|\Psi_6|$ for each condition, on a linear color scale from 0 to 1 (scale bars, 1 µm). **b** Cumulative distribution functions of local bond-orientational order $|\Psi_6|$ for all nine conditions, obtained from 10 SEM images per condition. Color indicates $T_{diss}$ (dark red 35 °C, orange 55 °C, yellow 75 °C). Curves lying lower and further right indicate a larger fraction of micelles in well-ordered hexagonal environments. The dashed vertical line marks $|\Psi_6| = 0.7$; the threshold reference value chosen to illustrate well-defined hexagonal coordination (the ranking is essentially independent of the reference value because CDF lines do not cross except at highest values of $|\Psi_6|$). For C1T55, 75.6% of micelles have $|\Psi_6| < 0.7$, compared with 27.8% for C2T55.

### 2.3.2 Crystallinity and grain size

Correlated-disordered patterns are globally amorphous. When the degree of correlation is sufficiently high, however, locally crystalline regions can emerge and coexist with a liquid-like state.[49–51] Controlling the extent of crystallinity within an amorphous material is important because it can influence its electrical, thermal, and optical properties.[20,52,53] To distinguish crystalline from liquid-like regions, and to quantify the crystalline fraction and grain size, we used both the modulus and the phase of $\Psi_6$. Two neighboring micelles were considered bonded when both had $|\Psi_6| > 0.55$ and their local lattice orientations, $\theta_6 = \arg(\Psi_6)/6$, differed by less than 7° (Methods). Because no standard criterion exists for this classification, the thresholds are necessarily somewhat arbitrary. We therefore applied identical criteria to every sample and confirmed that the crystallinity is reliably estimated by varying the $|\Psi_6|$ threshold by ± 0.05 and both angular tolerances by ±2° (Supplementary Table 1).

Crystalline domains were only detected C2T55, C3T55, C2T75, and C3T75 (Fig. 4a). Their crystalline domains differ in size and in the fraction of the film they occupy, and their lattice orientations, indicated by the colors, are isotropically distributed, as expected without a directing field. C2T55 showed the highest crystallinity, 68 ± 2%, with relatively large grains (147 ± 23 micelles, area-weighted mean), each covering up to several $\mu m^2$. Increasing the concentration from 2 to 3 mg $mL^{-1}$ at 55 °C reduced the crystallinity to 39 ± 5% and the grain size to 87 ± 6 micelles (Fig. 4b). Unlike the other temperatures, neither the micelle areal density nor, as shown below, the pitch changed appreciably between these two samples, nor did the micelle size, likely indicating that the monolayer was already saturated at 2 mg $mL^{-1}$. The additional polymer at 3 mg $mL^{-1}$ therefore could not raise the density but instead disrupted the packing. At 75 °C, the grains were smaller in area, consistent with the smaller micelles. Here, increasing the concentration from 2 to 3 mg $mL^{-1}$ raised the crystallinity from 38 ± 1% to 43 ± 3% while slightly reducing the grain size from 99 ± 7 to 83 ± 5 micelles, suggesting that the higher micelle number density produced more compact packing with more, but smaller, crystalline grains.

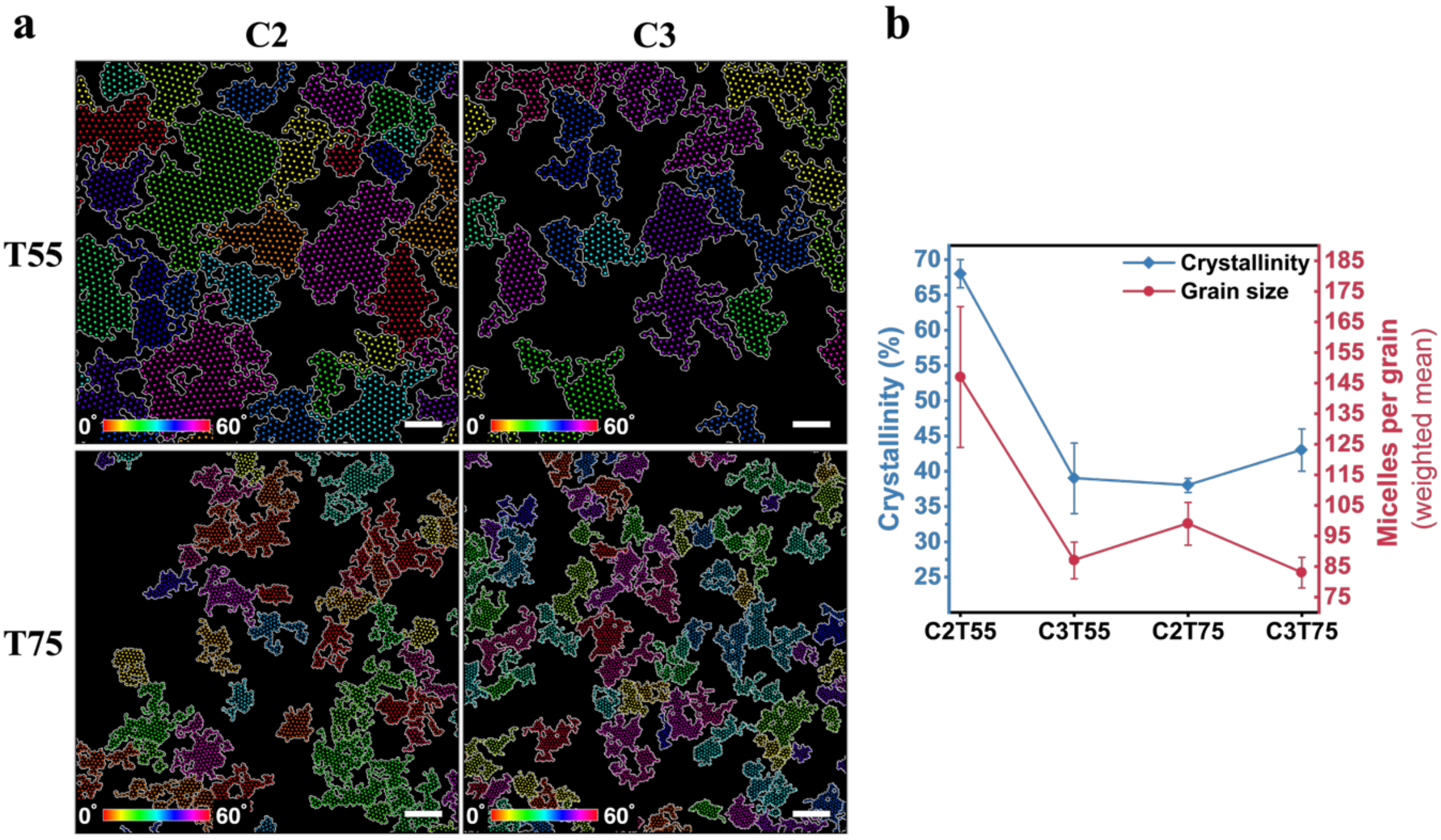

**Fig. 4 | Grain analysis. a** Representative maps of crystalline grains, colored by lattice orientation, $0° < \theta_6 < 60°$. Micelles that did not meet the criteria for inclusion in a grain (see Methods) are not shown (scale bars, 1 μm). **b** Percentage of micelles in crystalline grains (left axis, blue) and area-weighted mean number of micelles per grain (right axis, red). From C2T55 to C3T55, both crystallinity and grain size decreased; from C2T75 to C3T75, crystallinity increased while grain size decreased.

### 2.3.3 Nearest-neighbors spacing (short-ranged positional order)

Centre-to-centre distance between two neighboring features (i.e., pitch) is among the most fundamental design parameters in nanofabrication. Here we show that, by controlling the micelle size through $T_{diss}$ and the micelle number density through polymer concentration, the pitch obtained from a single PS-*b*-P2VP can be varied from 86 ± 3 nm to 247 ± 18 for C3T75 to C1T35, respectively (Fig. 5a). The pitch of each micelle is calculated as the mean length of the bonds to its nearest neighbors. Because it is defined within the neighbor cutoff, this metric is insensitive to density fluctuations on longer length scales. Within that range, however, the standard deviation (SD) of the pitch provides a measure of short-range positional order.

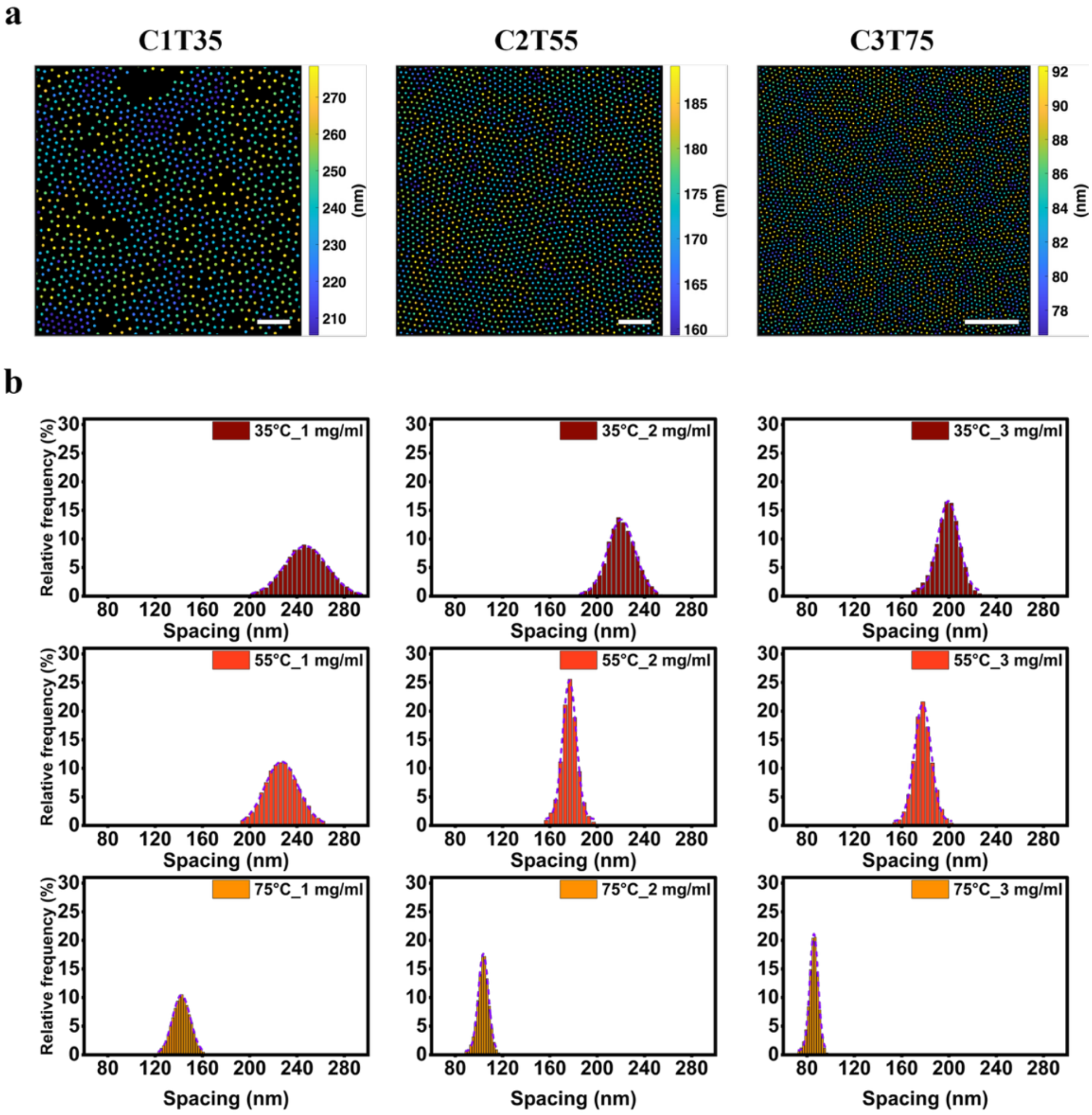

**Fig. 5 | Tuning the pitch with $T_{diss}$ and concentration.** **a** Representative maps of the pitch for selected conditions, calculated as the mean length of the bonds to its nearest neighbors; maps for the other conditions are shown in Supplementary Fig. 6 (scale bars, 1 μm). **b** Relative frequency distributions of the bond lengths between neighboring micelles for each condition, from 10 SEM images per condition ($N > 30,000$). Increasing the concentration narrowed the distribution and shifted it to smaller pitch, except between C2T55 and C3T55. Together, $T_{diss}$ and concentration tune the mean pitch almost three-fold (86–247 nm) with a single BCP of fixed molecular weight.

With one exception, increasing the concentration at each $T_{diss}$ reduced the mean pitch and narrowed its distribution (Fig. 5b). At 35 °C, increasing the concentration from 1 to 3 mg $mL^{-1}$ reduced the mean pitch from 247 ± 18 to 197 ± 9. At 55 °C, increasing it from 1 to 2 mg/mL reduced the pitch from 227 ± 14 to 177 ± 6 nm, consistent with C2T55 also showing the highest orientational order and crystallinity. The exception occurred between 2 and 3 mg $mL^{-1}$ at this temperature, where neither the mean pitch nor the SD changed. The loss of order at C3T55 is therefore primarily orientational rather than positional. At 75 °C, increasing the concentration from 1 to 3 mg $mL^{-1}$ reduced the pitch from 142 ± 7 to 86 ± 3 nm.

Together, $T_{diss}$ and concentration allow this thermo-responsive system to cover a pitch range of 86 to 247 nm with a single PS-*b*-P2VP of fixed molecular weight. Because the pitch is calculated from nearest-neighbors bond length, its SD reflects positional variation only within the cutoff range. Defects on longer length scales, such as the voids several micrometers wide in C1T35, are visible in the pitch maps (Fig. 5a) but are not captured by this metric. To quantify order at intermediate and long range systematically, we turn next to the $S(q)$ analysis.

### 2.3.4 Structure factor and pair-correlation function

The arrangement of the micelle monolayers can be described statistically through spatial correlations between micelle positions. The pair-correlation function $g(r)$ describes the relative probability density of finding a micelle at a distance $r$ from another, revealing positional correlations in real space.[54] The $S(q)$ provides complementary information in reciprocal space, where the positions, widths and intensities of scattering peaks can reveal characteristic length scales and the extent of positional order.[55,56] Because the micelles are large enough to be resolved individually by SEM, we determined their positions from representative images per condition and calculated $S(q)$ directly from these coordinates:

$$S(\boldsymbol{q}) = \frac{1}{N} \left| \sum_{j=1}^{N} e^{-i\boldsymbol{q} \cdot \boldsymbol{r}_j} \right|^2 \tag{2}$$

where $N$ is the number of micelles in one image and $\mathbf{r}_j$ is the position of micelle $j$. The one-dimensional $S(q)$ was obtained by azimuthal averaging over 10 images per condition details of the analysis are given in Methods.

The two-dimensional $S(q)$ for all nine conditions, plotted on a common color scale, shows rings instead of Bragg peaks (Fig. 6a), indicating that the packing is isotropic and lacks long-range crystalline order on the scale of the image. This is consistent with an overall amorphous structure in which crystalline grains of random orientation coexist with liquid-like regions. Nevertheless, the ring carries information about the packing. Its radius, width, and intensity correspond to the position, width, and height of the first peak of the azimuthally averaged $S(q)$ (Fig. 6b), and a first ring clearly separated from the second indicates weaker positional fluctuations. This separation was most pronounced for C2T55 and weakest for C1T35, following the trends in orientational order, crystallinity, and pitch uniformity described above.

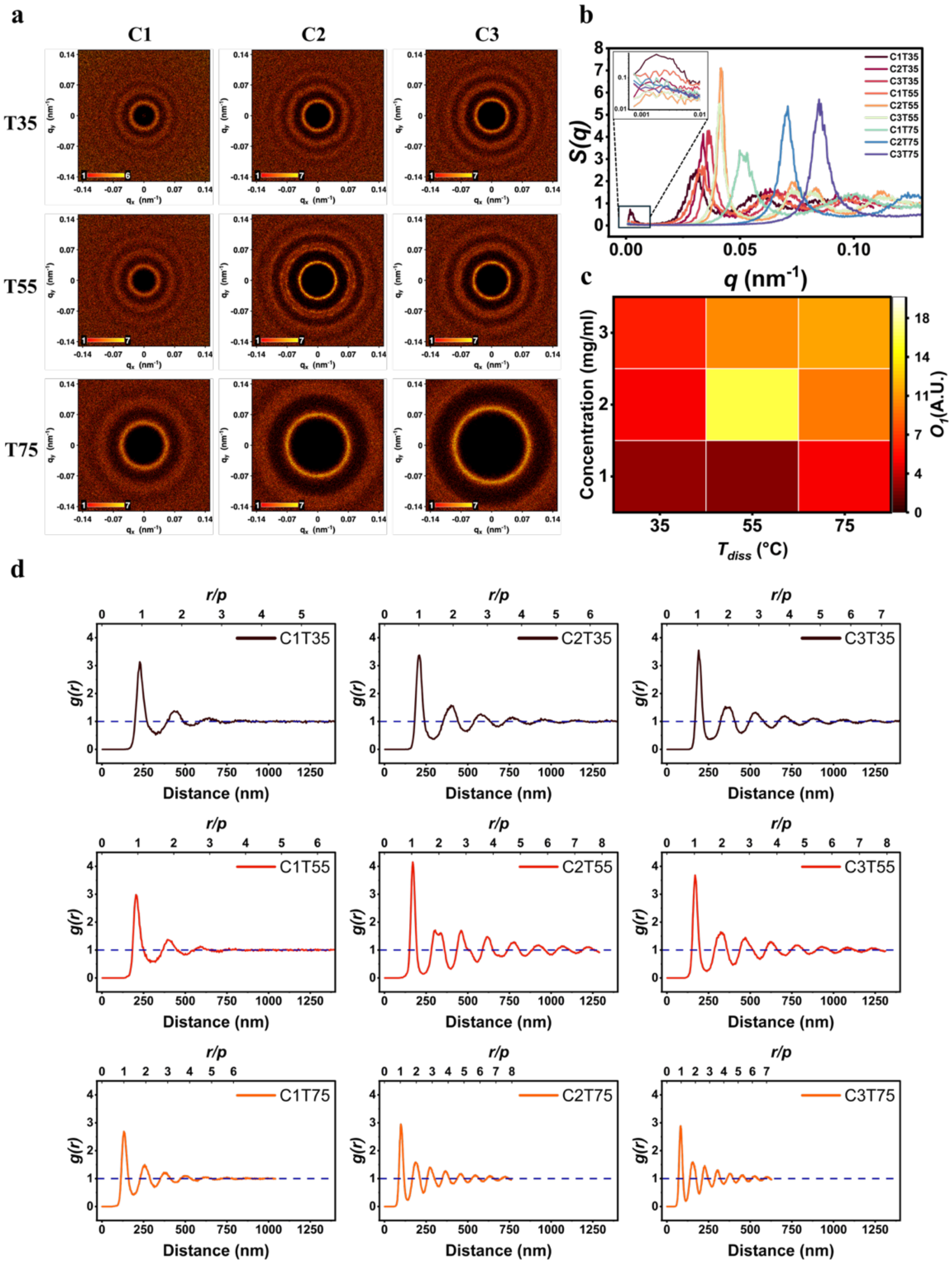

**Fig. 6 | Statistical characterization of order.** **a** Representative two-dimensional $S(\boldsymbol{q})$, calculated from the micelle positions in SEM images and plotted on a common color scale. The isotropic ring indicates an amorphous arrangement, and the dark region between the center and the first ring reflects suppressed $S$ at low $q$. **b** Azimuthally averaged $S(q)$, calculated for each of 10 SEM images per condition and then averaged over the images, showing strong suppression of density fluctuations between the first peak and $q = 0$ (inset, low-$q$ region). **c** Heatmap of the first-peak order index, $O_1$, for each condition; higher values indicate stronger correlative disorder. C2T55 showed the highest order. **d** Pair-correlation function, $g(r)$, as a

function of distance (bottom axis) and of distance scaled by the mean pitch (top axis). $g(r)$ was calculated for each of 10 SEM images per condition and then averaged.

Because $S(q)$ is a statistical measure over the whole image, whereas the bond-orientational order and pitch analyses characterize each micelle’s local environment, the two need not agree exactly. However, the trends were similar. Increasing $T_{diss}$ and concentration shifted the first peak to higher $q$, consistent with the decrease in pitch. At low $q$ (Fig. 6b inset), C1T35 showed a distinct feature at wave vectors corresponding to lengths of 0.7–1 µm, matching the large voids visible in its SEM images (Fig. 2a); beyond this feature, its $S(q)$ decreased, and all samples approached zero in this region, indicating strongly suppressed long-range density fluctuations, to which we return later. The form of the first peak reflects the uniformity of the arrangement: the peaks were smooth for most conditions but noisier for all C1 samples, indicating greater fluctuations in positional arrangement at short and intermediate range. The peak height, $S(q_1)$, measures the strength of positional correlations, information not captured by the local descriptors, as it extends beyond the first neighbor shell. C2T55 showed the highest $S(q_1)$, followed by C3T55, C3T75, and C2T75, the four conditions in which crystalline grains were detected, consistent with these grains contributing coherent correlations over several pitches. The width of the first peak reflects how far these correlations extend. To compare conditions with a single number, we combined the height and width of the first peak into a dimensionless index. The first peak lies at wave vector $\mathrm{q1} \approx 2\pi/\mathrm{p}$ and reflects the characteristic intermicellar spacings. Its full width at half maximum above the S = 1 baseline, $\Delta\mathrm{q}$, defines a correlation length, $\xi = 2\pi/\Delta q$. The first-peak order index is:

$$O_1 = \frac{S(q_1)}{\Delta q p} = \frac{S(q_1)\xi}{2\pi p} \tag{3}$$

where $p$ is the mean intermicellar spacing. Normalizing by $p$ makes $\mathrm{O}_1$ dimensionless, so conditions with different spacings can be compared directly. $\mathrm{O}_1$ increases when the peak becomes higher (stronger neighbor correlations), narrower (correlations extending over more spacings), or both. Analogous to the quality factor used for resonance peaks, $O_1$ can be read as the quality factor of the first peak, weighted by its height. Because $O_1$ condenses two properties into one value, it is suited to ranking conditions but not to characterizing them fully: two samples with the same $O_1$ can differ in peak height and width.

$O_1$ for each condition is shown in Fig. 6c. The degree of correlation was highest for C2T55, followed by C3T75, C3T55, and C2T75, and markedly lower for the remaining conditions. Compared with the ranking based on peak height alone, C3T75 moves ahead of C3T55 because of its narrower peak, clearly demonstrating that peak width provides additional information beyond it height. $O_1$ follows the same ranking as crystallinity (C2T55 > C3T75 > C3T55 > C2T75) but not as grain size, indicating that $O_1$ reflects how much of the film is ordered, not how large individual grains are. $O_1$ therefore provides a single, global measure for ranking the conditions, complementing the local descriptors, which remain necessary for designing packings with specific orientational or positional features. Because it reduces the degree of order to a single number, $O_1$ may also be useful for establishing structure–property relationships, in which a measured property is correlated with the order of the pattern.

The $g(r)$ provides a real-space view of the same correlations (Fig. 6d), with distances also expressed in units of the mean pitch $p$ (top axis) to show successive coordination shells. For all conditions, $g(r) = 0$ below an exclusion distance, followed by a first peak at $r \approx p$ and a depleted region before the second shell. Two features of $g(r)$ are not readily apparent in $S(q)$. First, the exclusion distance reflects the micelle size in solution and the repulsion between micelles rather than the dried micelle size. For all conditions it was approximately 1.5 times the mean dried micelle diameter, so that even the closest micelles were separated by a gap, consistent with micelles that packed while swollen and subsequently shrank in place. Second, only C2T55 showed a split second peak at $\sqrt{3}p$ and $2p$, a clear signature of the strong local order in the first two shells of the packing.[57] Beyond the first few shells, the peaks decayed and $g(r)$ approached asymptotic value of unity indicating the absence of any long-range ordering.

## 2.4 Number variance and hyperuniformity

In a hyperuniform system, $\lim\limits_{q \to 0} S(q) = 0$. Because this infinite-wavelength limit cannot be reached in a pattern of finite size, an empirical metric has been proposed, $H \equiv S(q \to 0)/S(q_1)$, where $S(q \to 0)$ is the value extrapolated to the origin and $S(q_1)$ is the height of the first dominant peak; a system with $H \lesssim 10^{-4}$ is considered as “effective” or “near” hyperuniformity.[58] In experimental studies, patterns with $H$ on the order of $10^{-2}$ have also been described as “nearly hyperuniform”.[59,60] This designation is not part of the original criterion, and the corresponding values of $H$ are typically obtained from $S(q)$ at the lowest accessible wave number rather than from an extrapolated $S(0)$. Such values should therefore be interpreted with caution,[61] because the lowest accessible wave number is set by the image size and is also the point most affected by finite-size effects.

Because the suppression of density fluctuations is central to hyperuniformity, analyzing these fluctuations directly gives further insight into point patterns whose structure is not known *a priori*. For instance, in the analysis of the photoreceptor patterns in the avian retina, the hyperuniformity inferred from $S(q)$ was verified with local density fluctuation analysis.[62] For a two-dimensional point pattern, the number variance $\sigma^2(R)$ measures how much the number of points within a circular window of radius $R$ varies from one place to another: it grows in proportion to the window area ($\sigma^2(R) \sim R^2$) for a random pattern but more slowly for a hyperuniform one.[12] Because $\sigma^2(R)$ is averaged over many windows and describes how fluctuations scale over a range of length scales rather than at a single wave number, it is less sensitive to noise than $S(q)$ at its lowest wave numbers. The degree to which density fluctuations are suppressed indicates the class of hyperuniformity.[15]

For finite experimental data, the scaling of $\sigma^2(R)$ is therefore a more robust basis for judging hyperuniformity than extrapolation of $S(q)$ to $q = 0$. On a log–log plot of $\sigma^2(R)$ against the window radius scaled by the mean pitch, $\mathrm{R/p}$, the slope gives the scaling exponent directly: a slope of 2 corresponds to a random arrangement, a slope of 1 to the surface-area scaling of class I hyperuniform systems, slightly above 1 for class II and intermediate values for class III.[15] This analysis requires care with finite images.[63] The largest window that fits within an image of side $L$ has radius $\mathrm{L}/2$, but this is only a geometric limit: as $R$ approaches $\mathrm{L}/2$, the number of distinct window positions that do not cross the image boundary falls toward one, and the variance can no longer be estimated reliably. Statistically representative sampling therefore requires windows considerably smaller than $\mathrm{L}/2$, and hence images large enough for the scaling of $\sigma^2(R)$ to be followed over a sufficient range of $R$. To allow a fair comparison between conditions, we scaled the window radius by the mean pitch $p$ of each condition and restricted it to $R \leq 15p$. The number variance was averaged over 10 SEM images per condition.

Figure 7 shows the number variance computed directly for each condition as a function of the scaled window radius $R/p$. The scaling exponent was obtained from the slope of a linear fit on a log–log plot, restricted to $5 \leq R/p \leq 15$ to exclude small windows, where $\sigma^2(R/p)$ is dominated by local structure. In all nine conditions, $\sigma^2(R/p)$ was lower throughout this range than for a random arrangement of the same density. For C3T35, C2T75, and C3T75, however, $\sigma^2(R/p)$ scaled as $(R/p)^2$, indicating that although density fluctuations are smaller than in a random arrangement, they grow in proportion to the window area; these patterns are therefore not hyperuniform. For the remaining six conditions (C1T35, C2T35, C1T55, C2T55, C3T55, and C1T75), $\sigma^2(R/p)$ scaled as $(R/p)^{2-\alpha}$ with $0 < \alpha < 1$, indicating that density fluctuations are progressively suppressed at larger length scales. Although the degree of suppression differs between them, these six patterns are consistent with class III hyperuniformity.[15] For C1T55, however, the exponent of 1.9 lies too close to the value of 2 expected for a non-hyperuniform arrangement, and its classification is therefore marginal within the analysed range of window sizes. We found no clear correlation between the degree of intermediate-range order and hyperuniformity. These results show the value of analyzing local density fluctuations directly:

$S(q)$ alone shows only that $S(q_{\text{min}})$ is strongly suppressed, whereas the scaling of $\sigma^2(R/p)$ allows the behavior of density fluctuations to be extrapolated to length scales beyond those accessible in the images.

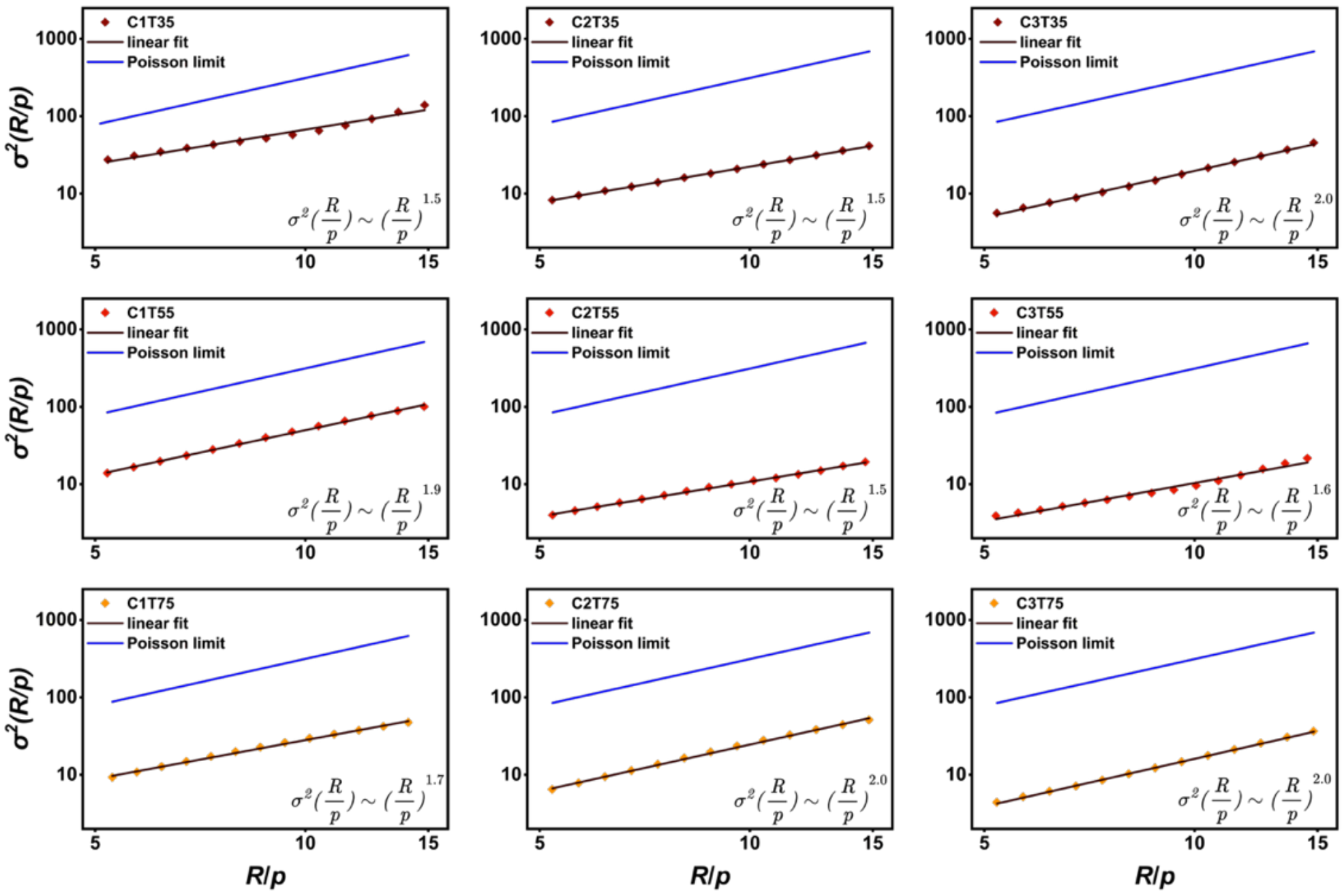

**Fig. 7 | Suppression of long-range density fluctuations across processing conditions.** Number variance, $\sigma^2(R/p)$, as a function of the window radius scaled by the mean pitch, $R/p$, for each condition (log–log axes), averaged over 10 SEM images per condition. Dark lines are linear fits over $5 \leq R/p \leq 15$, with the fitted exponent of $R/p$ shown for each condition; the blue line indicates a random (Poisson) arrangement. All conditions show lower $\sigma^2(R/p)$ than the random arrangement. For C3T35, C2T75, and C3T75, $\sigma^2(R/p)$ scales as $(R/p)^2$, indicating no hyperuniformity, whereas the other six conditions show slower growth, consistent with class III hyperuniformity.

## 3. Conclusions

We have shown that the dissolution temperature $T_{\text{diss}}$ of PS-*b*-P2VP in *m*-xylene sets the equilibrium micelle size and dispersity, which are retained on cooling and tarsnferred to the substrate. Combined with polymer concentration, which controls areal density up to saturation of monolayer, this provides a simple route to spin-coated monolayers with tunable micelle size, pitch, and degree of correlated disorder. With a single BCP of fixed molecular weight, the pitch spans 86–247 nm, well below visible wavelengths, without any change to the polymer chemistry, in a two-step process with no templating, metal infiltration or post-assembly annealing. We attribute this control to the jamming of solvent-swollen micelles that then shrink in place on drying.

The resulting monolayers are globally amorphous, with randomly oriented crystalline grains coexisting with liquid-like regions; both the crystalline fraction and the grain size depend on the processing conditions. Local descriptors (bond-orientational order, crystallinity, and pitch uniformity) and statistical ones ($S(q)$ and $g(r)$) ranked the conditions consistently. The most ordered packing came from uniform yet relatively large micelles at the saturation density of the monolayer (C2T55), with positional correlations extending over about eight pitches. To compare conditions on a single scale, we introduced a dimensionless first-peak order index, $O_1$, which combines the height and width of the first $S(q)$ peak. Such an index should be useful wherever a property of a pattern is to be related to its degree of order.

In six of the nine conditions, the number variance grew more slowly than the window area, consistent with class III hyperuniformity. Finite image size limits how closely the hyperuniform limit can be tested, but these results show that hyperuniform packings can be obtained and their order tuned by solution-controlled self-assembly. Further parameters, such as the block copolymer molecular weight and polymer–solvent chemistry, offer considerabe scope for further optimization toward patterns tailored to specific applications.

Open questions remain, notably why *m*-xylene and toluene, closely matched in solubility parameter and surface tension, differ so markedly in the temperature sensitivity of micelle assembly, and how the micelle structures in solution compare with those in the dried films. These results build on our earlier work on BCP lithography as a versatile, wafer-scale patterning platform for nanostructures with tailored geometries on glass and silicon.[28,29,64]

Engineered disorder, long exploited by nature, thus becomes an additional design freedom for nanopatterned surfaces: one that can be tuned in solution and quantified with a single metric. Because pitch, feature size and degree of order can be varied and quantified on one platform, the method enables layouts to be screened for functions that are hard to predict, and disorder tolerance to be tested: how much deviation from the ideal layout a given function can absorb, or benefit from.

## Methods

**Materials.** Poly(styrene)-*block*-poly(2-vinylpyridine) ($M_n$= 195-*b*-165 kg $mol^{-1}$, dispersity of $M_w/M_n$ = 1.03) was purchased from Polymer Source Inc. (Dorval, Canada) and used as received. Anhydrous *m*-xylene, anhydrous toluene (both, ≥99%), acetone and isopropyl alcohol (IPA) (both ACS reagent, ≥99.5%) were purchased from Sigma-Aldrich. Silicon wafers (prime, 3”, p-type, <100>, 1–10 Ω·cm) were purchased from MicroChemicals GmbH (Ulm, Germany).

**Micelle solution preparation.** PS-*b*-P2VP was weighed into glass vials, and *m*-xylene was added gravimetrically, with the required mass calculated from its density, to give concentrations of 1, 2, and 3 mg $mL^{-1}$. The vials were stirred gently overnight (~16 h) in a water bath at 35, 55, or 75 °C ($T_{\text{diss}}$). The heater was then switched off, and the solutions were allowed to cool to room temperature before being filtered through 0.22 µm polypropylene syringe filter and used for spin-coating.

**Micelle solution turbidity.** BCP solutions (1, 2, and 3 mg $mL^{-1}$) in *m*-xylene were prepared at 35 °C as described above. Optical transmission at 500 nm was measured with a double-beam UV-2600i spectrophotometer (Shimadzu, Japan) equipped with a TCC-100 temperature-controlled cell holder (Shimadzu, Japan), using quartz cuvettes with a 10 mm optical path (Hellma, Germany). A baseline correction was performed first, and a cuvette containing pure *m*-xylene was kept in the reference beam throughout. Each solution was heated from 35 to 65 °C in 10 °C steps and then to 70 °C, the upper limit of the holder, before being cooled to 20 °C. At each temperature, the solution was held at the set point for 20 min to reach thermal equilibrium before transmission was measured.

**Substrate cleaning and spin-coating.** Silicon wafers were cut into 20 × 20 $mm^2$ substrates and cleaned in piranha solution (3:1 v/v $H_2SO_4$:$H_2O_2$) at 80 °C for 30 min. The substrates were rinsed with Milli-Q water, cleaned by $O_2$ plasma (Tergeo, PIE Scientific; $O_2$ 7 sccm, 150 W) for 5 min, rinsed with acetone and IPA, and were $N_2$ dried. For each substrate, 200 µL of micelle solution was dispensed and spin-coated in one step at 3000 rpm for 30 s.

**Liquid AFM imaging and micelle size analysis.** Micelle height and diameter were measured by AFM in Mili-Q water medium to eliminate capillary forces between the tip and the sample, using a FastScan system (Bruker, Santa Barbara, CA, USA) in PeakForce mode with SNL-10 (cantilever C) probes (Bruker). For each condition, four 5 × 5 $µm^2$ areas of the substrate were imaged at 2048 lines per image, giving more than 5000 micelles per condition. Images were analyzed with Gwyddion 2.66[65] : they were levelled using the flatten-base function, the minimum height was set to zero, and individual micelles were selected by height thresholding. The equivalent disc radius and maximum height of each micelle are reported as the micelle radius and height, respectively.

**Scanning electron microscopy.** For each condition, five independent substrates were prepared, sputter-coated with a 5 nm gold layer (Sputter Coater ACE600, Leica Microsystems, Germany), and imaged with a GeminiSEM 360 (Zeiss, Germany) using an InLens detector at an accelerating voltage of 2 kV and a working distance of 3 mm. Two images per substrate were captured with a field of view of 30.00 × 22.50 $µm^2$ at 4096 × 3072 pixels.

**Image analysis and micelle detection.** Micelles were detected in the SEM images by watershed segmentation using a custom MATLAB script, and their centroids were determined. Depending on the processing conditions, at least 11000 micelles were detected per image. Delaunay triangulation of the centroids defined the nearest-neighbor connectivity. Two micelles were considered neighbors if their separation was below a cutoff distance, set for each condition as the position of the minimum between the first two peaks of the pair-correlation function $g(r)$. These neighbors were used to calculate the hexatic bond-orientational order parameter from Eq. 1, and the mean length of the bonds to them defined the pitch of each micelle. All the subsequent values reported are means +/- SD averaged over the 10 SEM images.

**Crystallinity and grain size.** The local lattice orientation of each micelle was defined as $\theta_6 = \arg(\Psi_6)/6$. Crystalline grains were seeded by micelles surrounded by two complete, concentric hexagonal shells of neighbors (12; with cutoff defined above) with $|\Psi_6| > 0.55$, in which all bonded neighbors within the shells differed in $\theta_6$ less than 7°. Each seed was grown outward by adding bonded micelles with $|\Psi_6| > 0.55$ and $\theta_6$ within 7° of the grain's mean orientation. Micelles belonging to a grain were classified as crystalline and all others as liquid-like. The grain size is reported as the area-weighted mean number of micelles per grain, and the degree of crystallinity as the fraction of crystalline micelles among all detected micelles.

Structure factor. A two-dimensional Hann window was applied to suppress spectral leakage from the edges of the field of view ($L_x \times L_y$), and $S(q)$ was normalized by window energy to compensate for the weighting. $S(q)$ was evaluated on the discrete wavevectors permitted by the field of view, $q = 2\pi(n_x/L_x, n_y/L_y)$ with integer $n_x$ and $n_y$. The $q = 0$ term and its eight adjacent modes ($|n_x|, |n_y| \leq 1$), were excluded to remove spectral leakage introduced by the Hann window. The one-dimensional $S(q)$ was obtained by azimuthal averaging in shell with lowest shell centred at $q = 5.27 \times 10^{-4}$ $nm^{-1}$. The reported $S(q)$ is the mean of 10 SEM images.

## Data Availability

The data supporting the findings of this study are available within the paper and its Supplementary Information. Raw AFM and SEM images and micelle coordinates are available from the corresponding author on reasonable request.

## Code Availability

The custom MATLAB code used in this study is available from the corresponding author on reasonable request**.**

## Acknowledgments

This work was supported by the Royal Society through a Research Grant (RGS\R1\231146).

## Author Contributions

A.P., M.M. and I.P. conceived the study. A.P. designed and performed the experiments, developed the image-analysis code, analysed the data and wrote the original draft. M.M. and I.P. supervised the work and contributed to the experimental design. M.M. acquired funding. All authors discussed the results and contributed to reviewing and editing the manuscript.

## Competing interests

The authors declare no competing interests.

Supplementary information for

# Controlling disorder in monolayers of self-assembled block copolymer micelles

*Arash Pirouz,*[1,2] *Ioannis Papakonstantinou*[3] *and Martyna Michalska*[1,2]*

[1]*Department of Mechanical Engineering, University College London, Torrington Place, London WC1E 7JE, UK.*

[2]*Manufacturing Futures Lab, UCL East, Marshgate, London E20 2AE, UK.*

[3]*Photonic Innovations Lab, Department of Electronic and Electrical Engineering, University College London, Torrington Place, London WC1E 7JE, UK.*

*email: m.michalska@ucl.ac.uk

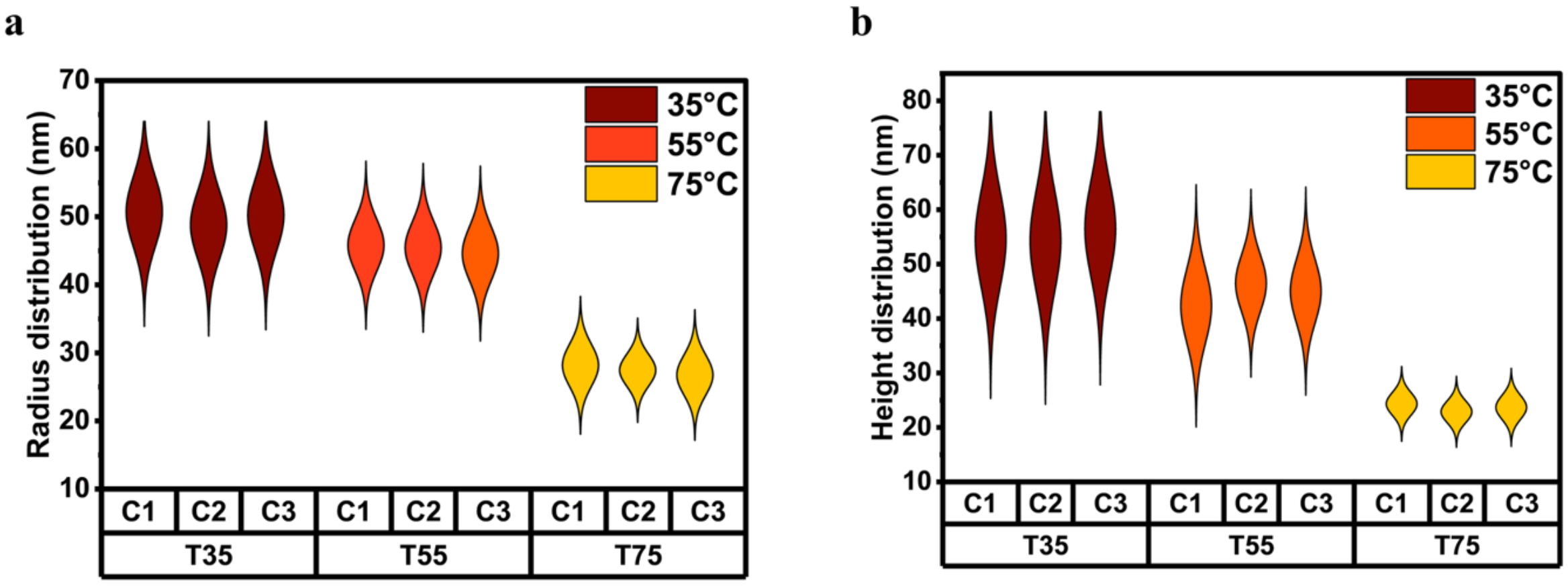

**Supplementary Fig. 1 | Effect of polymer concentration on micelle size. a,** Micelle radius and **b,** micelle height distributions for solutions of 1, 2, and 3 mg $mL^{-1}$ prepared at $T_{\text{diss}}$ = 35, 55, and 75 °C, measured by liquid AFM ($n > 5,000$ micelles per condition). At each $T_{\text{diss}}$, concentration had little effect on either distribution, whereas both radius and height changed markedly with $T_{\text{diss}}$.

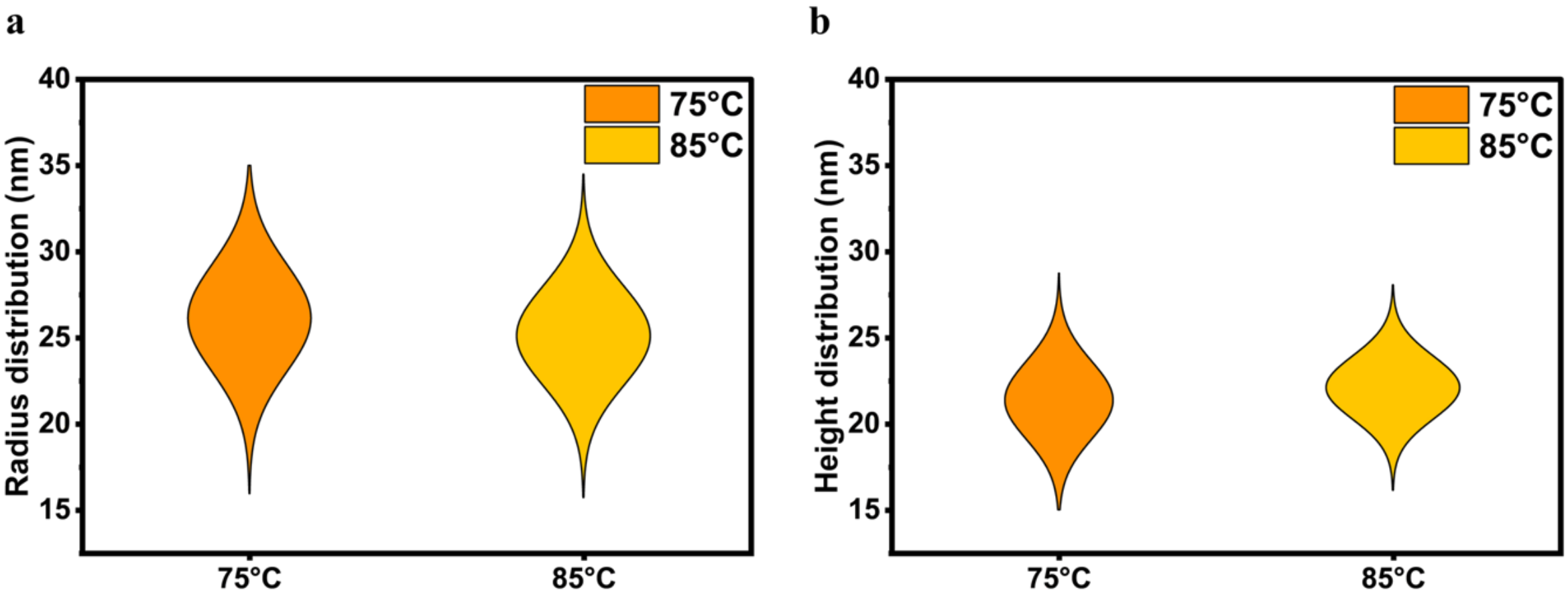

**Supplementary Fig. 2 | Micelle size does not change further above $T_{\text{diss}}$ = 75 °C. a** Micelle radius and **b** micelle height distributions for 2 mg $mL^{-1}$ solutions prepared at $T_{\text{diss}}$ = 75 and 85 °C, measured by liquid AFM ($n > 5,000$ micelles per condition). Neither distribution changed appreciably between the two temperatures.

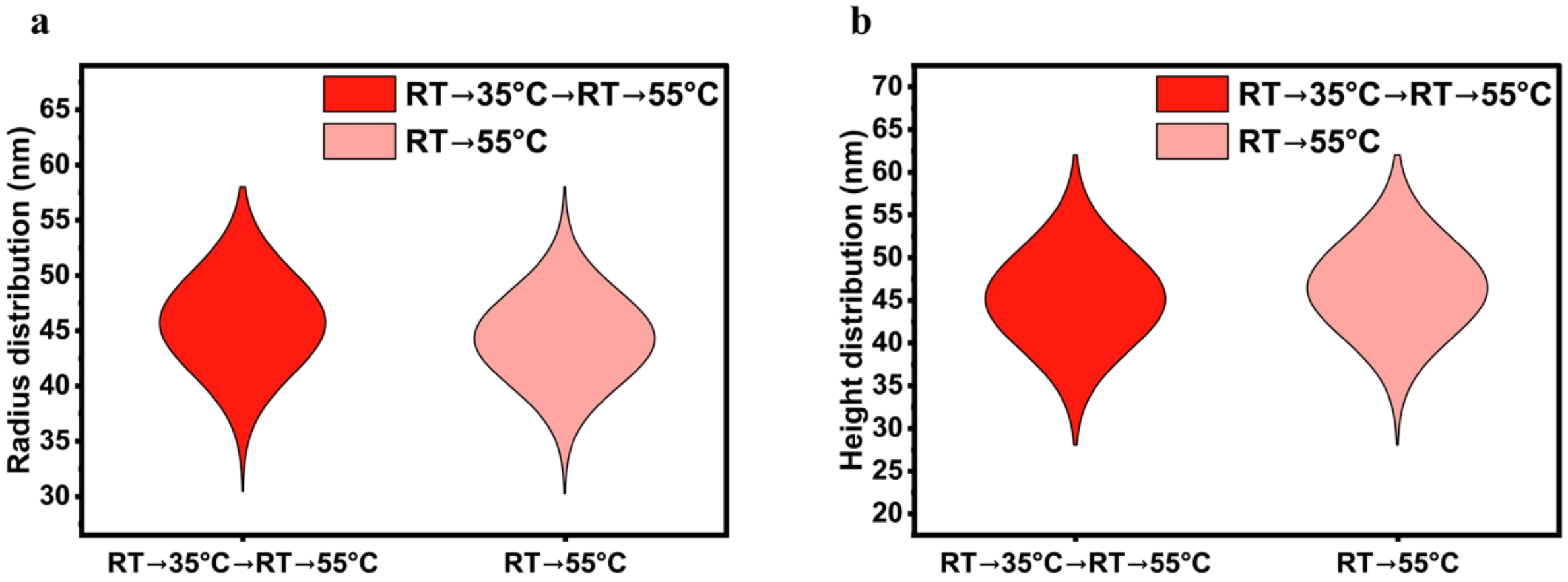

**Supplementary Fig. 3 | Micelle size is independent of thermal history.** **a** Micelle radius and **b** micelle height distributions for 2 mg $ml^{-1}$ PS-*b*-P2VP solutions in *m*-xylene prepared by two thermal paths: (i) dissolution at room temperature (RT), heating to 35 °C, cooling to RT, and heating to 55 °C; and (ii) direct heating to 55 °C. In both cases, micelle size was measured after cooling to RT, by liquid AFM ($n > 5,000$ micelles per condition). Neither distribution differed appreciably between the two paths.

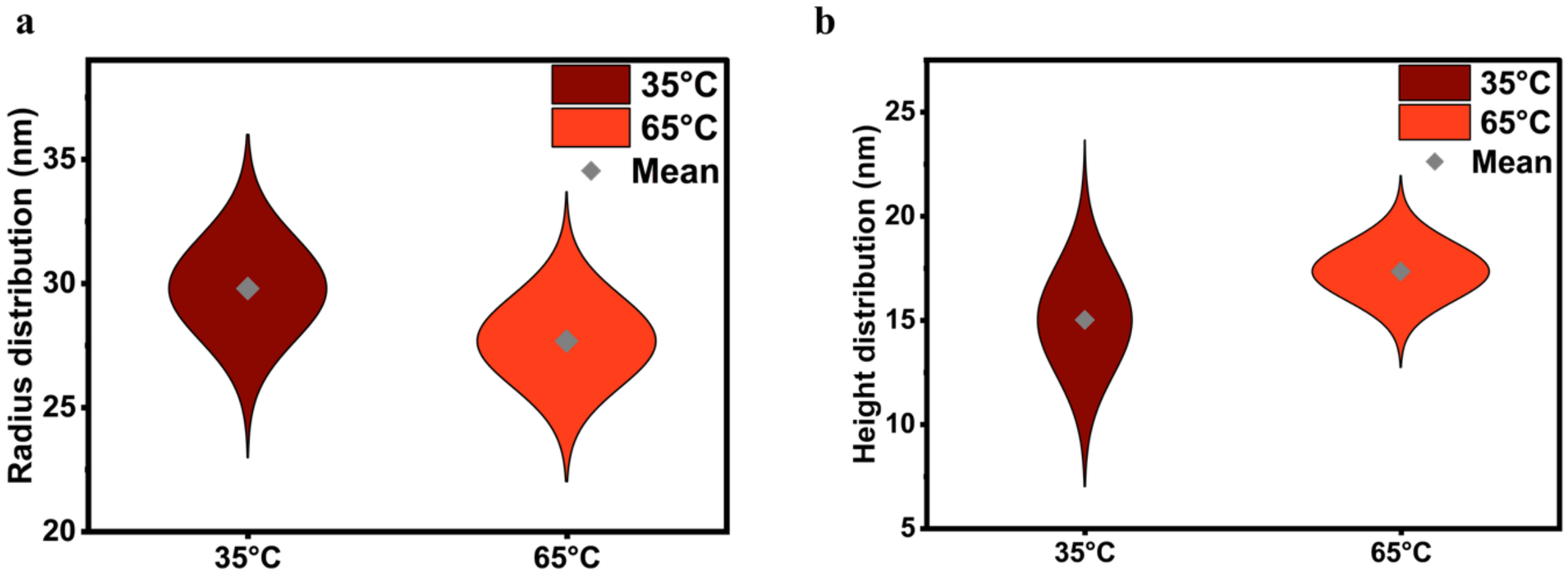

**Supplementary Fig. 4 | Effect of $T_{diss}$ on micelle size in toluene.** **a** Micelle radius and **b** micelle height distributions for PS-*b*-P2VP solutions in toluene prepared at $T_{diss}$ = 35 and 65 °C, measured by liquid AFM ($n > 5000$ micelles per condition). Increasing $T_{diss}$ by 30 °C reduced the mean radius only slightly, from 30 to 28 nm, without changing the width of its distribution, whereas the height distribution narrowed and the mean height increased from 15 to 17 nm.

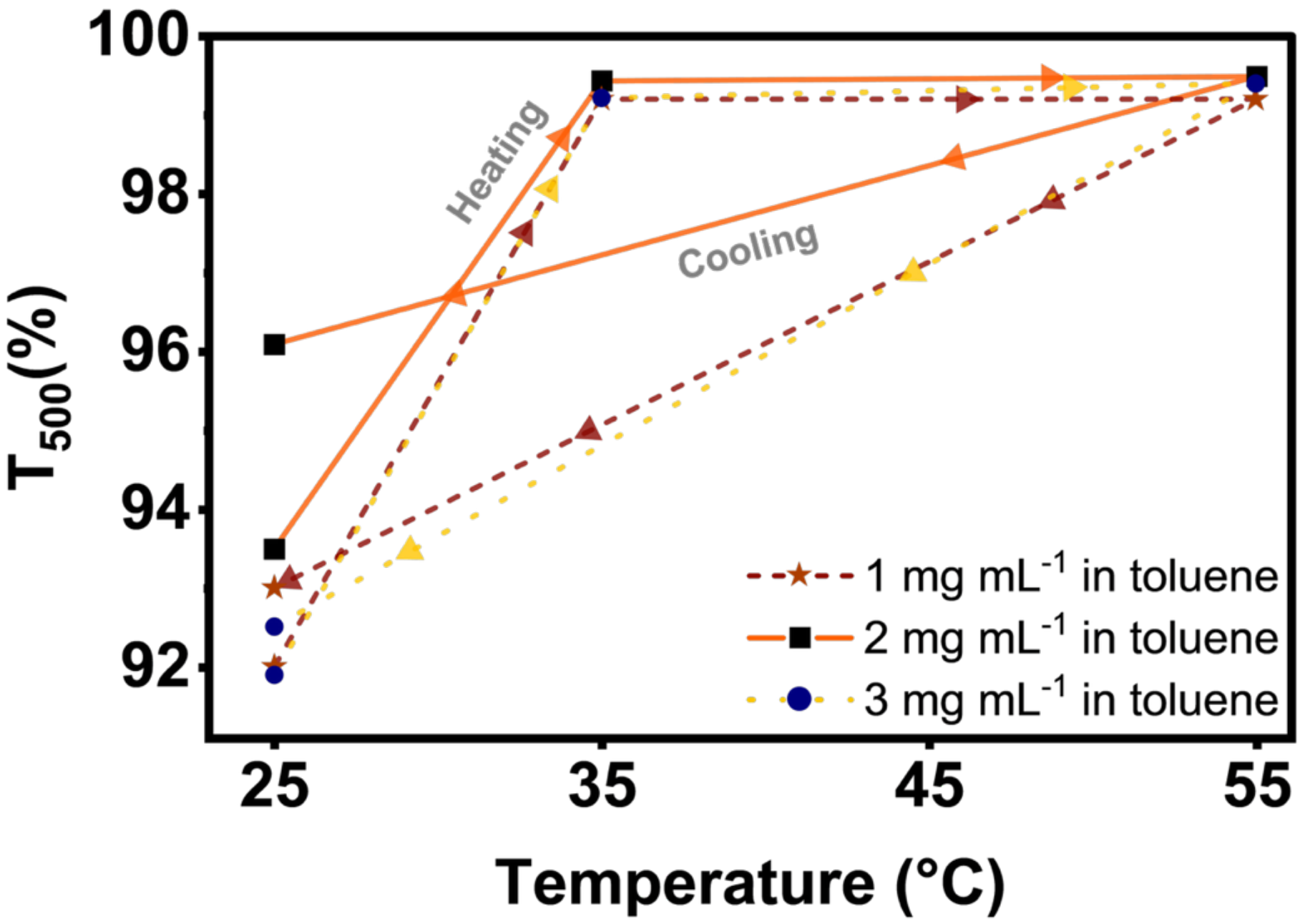

**Supplementary Fig. 5 | Reversible temperature response of PS-*b*-P2VP solutions in toluene.** Optical transmission at 500 nm of 1, 2, and 3 mg $mL^{-1}$ solutions in toluene prepared at 25 °C, measured at 25, 35, 45, and 55 °C in a temperature-controlled cell holder and again after cooling to 25 °C. Transmission increased between 25 and 35 °C, remained constant up to 55 °C, and on cooling returned to within 1% of its initial value. In contrast to the *m*-xylene solutions (main text Fig. 1c), the temperature response was reversible, and transmission did not decrease with increasing concentration.

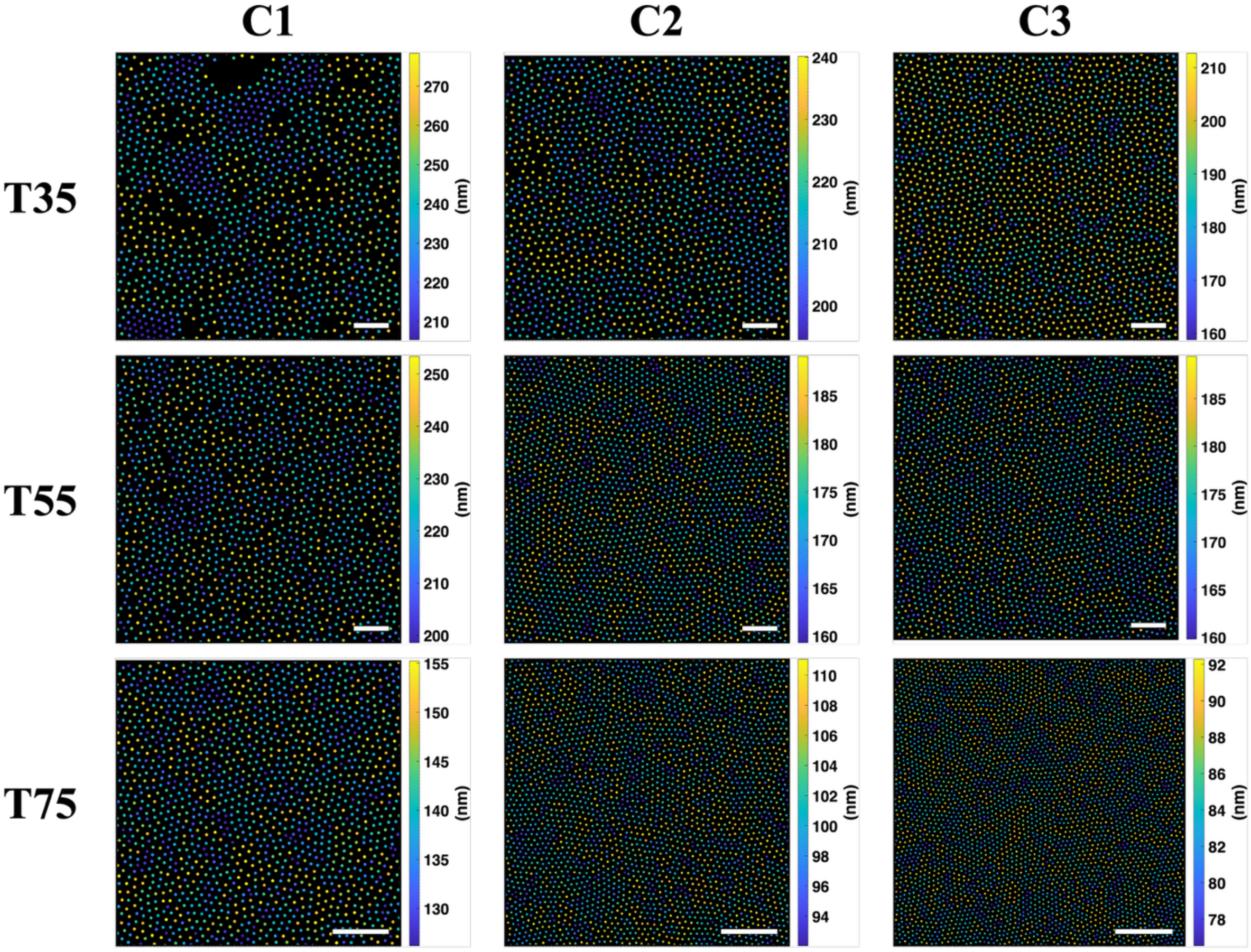

**Supplementary Fig. 6 | Local pitch for all processing conditions.** Representative maps of the local pitch for each of the nine conditions, where the pitch of each micelle is the mean length of the bonds to its nearest neighbors (scale bars, 1 μm).

**Supplementary Table 2| Crystallinity and its sensitivity to the classification thresholds.**

| Sample ID | Crystallinity (%) | Lower bound crystallinity (%) | Upper bound crystallinity (%) |
| --- | --- | --- | --- |
| C2T55 | 68 | 50 | 78 |
| C3T55 | 39 | 17 | 57 |
| C2T75 | 38 | 8 | 74 |
| C3T75 | 43 | 13 | 57 |

Crystallinity: percentage of micelles that belong to a crystalline grain. Grains were seeded at micelles surrounded by two complete, concentric hexagonal shells of bonded neighbours ($|\Psi_6| > 0.55$, neighbouring orientations differing by $< 7°$) and grown through bonded micelles within 7° of the grain's mean orientation. Lower and upper bounds are the minimum and maximum crystalline fractions obtained by recomputing the classification for all nine combinations of $|\Psi_6|$ threshold ±0.05 and angular tolerances ±2°; the two-shell seed condition was kept fixed.